\documentclass[letterpaper, 11pt, onecolumn]{article}
\pdfoutput=1 %

\usepackage{lmodern,booktabs,authblk,tocloft}
\usepackage[margin=1in]{geometry}
\usepackage{graphicx}
\usepackage{pgfplots}
\pgfplotsset{compat=1.18}

\usepackage[english]{babel}
\usepackage[utf8]{inputenc}
\usepackage[useregional]{datetime2}
\DTMusemodule{english}{en-US}

\usepackage{amsmath,amsthm,amssymb,amsfonts,physics,dirtytalk,enumitem, thm-restate}

\usepackage[dvipsnames]{xcolor}
\definecolor{newcolor}{hsb}{0.6,1,0.75}
\definecolor{lowcol}{RGB}{6, 172, 211}
\definecolor{midcol}{RGB}{188, 207, 183}    
\definecolor{highcol}{RGB}{220, 83, 24}     %

\usepackage{algorithm}
\usepackage[noend]{algpseudocode}

\usepackage{amsmath,amssymb,amsthm,amsfonts,latexsym,bbm,xspace,thm-restate}
\usepackage{graphicx,float,mathtools,braket,mathdots}
\usepackage{booktabs,forest,soul,comment}
\usepackage{bold-extra}

\usepackage{enumitem}
\setlist{
	listparindent=\parindent,
	parsep=0pt,
}

\usepackage[colorlinks = true,
            urlcolor=lowcol,
            linkcolor=lowcol,
	        citecolor=lowcol,
	      unicode]{hyperref}
\usepackage[capitalise,nameinlink,noabbrev]{cleveref}
\crefname{equation}{}{}

\newtheorem{theorem}{Theorem}
\newtheorem{lemma}[theorem]{Lemma}

\crefname{fact}{Fact}{Facts}

\theoremstyle{definition}
\newtheorem{definition}[theorem]{Definition}

\DeclareMathOperator*{\E}{\mathbb{E}}

\DeclareMathOperator{\poly}{poly}
\DeclareMathOperator{\polylog}{polylog}

\mathchardef\mhyphen="2D %

\makeatletter
\DeclareRobustCommand\bfseries{%
  \not@math@alphabet\bfseries\mathbf
  \fontseries\bfdefault\selectfont\boldmath}
\makeatother

\newcommand{\R}{\mathbb{R}}
\newcommand{\C}{\mathbb{C}}

\newcommand{\N}{\mathbb{N}}
\newcommand{\Z}{\mathbb{Z}}

\def\poly{\mathrm{poly}}

\title{
    \huge
    Quantum Hermite Transform and\\ Gaussian Goldreich-Levin
}

\title{Efficient Quantum Hahn Transform}

\author[1]{Akul~Sethi}
\author[1,2]{Ning~Bao}

\affil[1]{Northeastern University, Boston, MA 02115, United States}
\affil[2]{Brookhaven National Laboratory, Upton, NY 11973, United States}

\date{}

\def\H{\ensuremath\mathcal{H}}
\def\E{\ensuremath\mathcal{E}}
\def\C{\ensuremath\mathbb{C}}
\def\R{\ensuremath\mathbb{R}}
\def\Z{\ensuremath\mathbb{Z}}
\def\N{\ensuremath\mathbb{N}}

\newcommand{\inner}[2]{\langle{}#1,#2\rangle}

\newcommand{\ceil}[1]{\lceil#1\rceil}

\DeclareMathOperator*{\im}{Im}

\begin{document}

\maketitle

\begin{abstract}
  We present a quantum algorithm for the discrete Hahn transform, $H^{(\alpha,\beta)}$, which for fixed $\alpha,\beta > -1/2$ scales logarithmically in both the dimension and the inverse of the error parameter. This provides an exponential improvement, in the number of qubits, over the approach of Prakash et al. We achieve this by utilizing a connection between the Hahn and Kravchuk transform at $\alpha = \beta = 1/2$ and then leveraging the recent efficient Kravchuk transform. To achieve the transform at other values of $\alpha,\beta$ we show that $H^{(\alpha,\beta)}(H^{(1/2,1/2)})^{-1}$ can be equated with the time-evolution operator of an efficiently simulateable Hamiltonian and then composing this operator with $H^{(1/2,1/2)}$ gives the desired result. We fast-forward this time-dependent Hamiltonian using standard block-encoding techniques. 
\end{abstract}

\setlength{\cftbeforesecskip}{2pt} 
\setlength{\cftbeforesubsecskip}{1pt} 
\setcounter{tocdepth}{2}
\tableofcontents

\newpage

\section{Introduction}

Recent work in quantum algorithms has sought efficient algorithms for orthogonal polynomial transforms \cite{jain2025efficientquantumhermitetransform,guan2026quantumkravchuktransformusing,prakash2026quantumalgorithmsorthogonalpolynomial}. Given a family of orthogonal polynomials, such transforms map computational basis states into "polynomial" states with amplitudes given by the polynomial. Such a transform is useful for a multitude of reasons. For instance, if the polynomial family has physical significance, as in the case of the Hermite polynomials, then we get a way to switch into a basis which is natural suited for studying a particular physical system \cite{jain2025efficientquantumhermitetransform}. In the case where a Hamiltonian is diagonal in a polynomial basis, then an efficient transform for that basis gives an efficient algorithm for fast-forwarding the Hamiltonian: simply switch into the diagonal basis, fast-forward the diagonal map, and switch back. 

This work is concerned with a quantum Hahn transform (QHT, not to be confused with the quantum Hermite transform). The Hahn polynomials are a discrete orthogonal family of polynomials from the Askey scheme. They are defined on the lattice $\{0, \dots, N\}$ and parameterized by two real parameters $\alpha,\beta$. Recent work of Prakash et al. \cite{prakash2026quantumalgorithmsorthogonalpolynomial} tackles a large class of discrete polynomials including the Charlier, Meixner, and Hahn polynomials. For the discrete Hahn polynomials, they are only able to provide an $\mathcal{O}(N \polylog(N + \alpha + \beta + 1)/\epsilon)$-time Hahn transform where $\epsilon$ denotes the approximation error and $N$ is the dimension of the Hilbert space. In the qubit model, circuits act on a Hilbert space of the form $(\C^2)^q$ where $q$ is the number of qubits and so their transform is exponential in $q$. 

In our work, we present an $\mathcal{O}(\polylog(N,1/\epsilon))$-time Hahn transform for $\alpha,\beta > -1/2$ which provides an exponential improvement over Prakash et al. Note however, that our time-complexity bound does not include $\alpha,\beta$. We instead fix a set of allowable $\alpha,\beta$ and absorb the dependence on these values into the constants of the bound. Further work must be done to make this dependence poly-logarithmic. In the future we hope to expand upon this result by expanding to all allowable values of $\alpha,\beta$ and by providing a physically relevant family of Hamiltonian's which can be fast-forwarded using this transform.

If $\cdot$ is an operator than $||\cdot||$ denotes the operator norm. For $n \in \N$ we will use $[n]$ to denote the set $\{1, \dots, n\}$ and $[[n]]$ to denote the set $\{0, \dots, n\}$. For $x \in \R$ we define $x^{\underline{n}} = (x)(x - 1)\dots(x - n + 1)$ and $x^{\overline{n}} = (x)(x + 1)\dots(x + n - 1)$ where $x^{\underline{0}} = x^{\overline{0}} = 1$. We will use $\poly (x_1,\dots,x_n) \coloneqq \{f(x_1,\dots,x_n): \R_{\geq 0} \rightarrow \R_{\geq 0} : f \in \mathcal{O}(p) \text{ for some polynomial $p$ in $x_1,\dots,x_n$}\}$ and $L(n)$ to be the set of all $n \times n$ complex matrices. Define $\mathcal{Q}^n \cong (\C^2)^{\otimes n}$.

\subsection{Conventions and Main Result}

Let $N \geq 1$ be an integer, $\alpha,\beta > -1/2$ be reals, and define $s = \alpha + \beta$. For all $n,x \in [[N]]$ define the Hahn polynomials
\begin{equation}
  Q_{n}(x;\alpha,\beta,N) = {}_3 F_2 \left(\substack{-n , -x , \alpha + \beta + 1 + n \\ -N, 1 + \alpha}; 1\right)
\end{equation}
with weight and squared norm
\begin{equation}
  \omega_x = \binom{x + \alpha}{x}\binom{N - x + \beta}{N - x}, \quad h_n = \sum_{x = 0}^N \omega_xQ_n(x)^2 = \frac{(-1)^n(n + s + 1)^{\overline{N + 1}}(\beta + 1)^{\overline{n}} n!}{(2n + s + 1)(\alpha + 1)^{\overline{n}}(-N)^{\overline{n}} N!} \label{eq:hanh_norm}
\end{equation}
respectively \cite{NIST:DLMF}. For real functions $f,g$ defined on the lattice $[[N]]$ we define the inner products 
\begin{equation}
  \inner{f}{g}_{\ell_2} = \sum_{x = 0}^N f(x)g(x), \quad \inner{f}{g}_\omega = \sum_{x = 0}^N \omega_x f(x)g(x)
\end{equation}
Under these definitions we have that under the correct normalization Hahn polynomials are orthonormal i.e. 
\begin{equation}
  \inner{Q_n/h_n}{Q_m/h_m}_\omega = \delta_{nm}
\end{equation}

With this, we can define the real orthogonal transform $H_{N}^{(\alpha,\beta)}$ to be the $(N + 1) \times (N + 1)$ matrix with entries
\begin{equation}
  (H_{N}^{(\alpha,\beta)})_{n,x} = \sqrt{\frac{\omega_x}{h_n}} Q_n(x;\alpha,\beta,N)
\end{equation}

In this paper, we will be using the standard qubit model including ideal access single qubit rotations. Let $d = N + 1$ and $q = \ceil{\log N}$. 
Let $U$ be a unitary on $\C^d$ and $q = \ceil{\log_2 d}$. For some $a \in \Z_{\geq 0}$ define the canonical inclusion
\begin{equation}
  J_a : \C^d \rightarrow \mathcal{Q}^{q} \otimes \mathcal{Q}^a, \quad J_a\ket{x} = \ket{z}\ket{0^a}
\end{equation}
where $z$ is the length $q$ bitstring representation of $x$. We say that some circuit $V$ $\epsilon$-approximates $U$ with $a$ ancillary qubits if 
\begin{equation}
||VJ_a - J_a U|| < \epsilon
\end{equation}

A $b$-bit rational parameter is represented by a signed binary numerator and a positive binary
denominator, each of length at most $b$.

In this paper, we will prove the following theorem:

\begin{theorem}
  Fix compact rectangle $\mathcal{R} = [x_1,x_2] \times [y_1,y_2] \subset (-1/2,\infty)^2$ containing $(1/2,1/2)$. For $N \geq 1$ and rational parameters $(\alpha,\beta) \in \mathcal{R}$ specified with $b$ bits and $0 < \epsilon < 1/2$ there is a circuit $\overline{H}_{N}^{(\alpha,\beta)}$ on $\mathcal{Q}^{q} \otimes \mathcal{Q}^{a}$ such that 
  \begin{equation}
    ||\overline{H}_{N}^{(\alpha,\beta)} - H_{N}^{(\alpha,\beta)}|| < \epsilon
  \end{equation}
  where $a$ and the number of gates is 
  \begin{equation}
    \poly (q, b, \log (1/\epsilon))
  \end{equation}
  gates and qubits.
  \label{thm:main}
\end{theorem}

We will fix $\mathcal{R},N,q,$ and $d$ for the rest of the paper.

\subsection{Time-Dependent Hamiltonian Simulation}
\label{section:simulation}

In this section, we review the necessary background on time-dependent Hamiltonian simulation. Say we had a piecewise continuous Hermitian valued map $H : [0,T] \rightarrow L(n)$. In quantum mechanics the following ODE is referred to as Schrodingers equation: $i\dot U(t) = H(t)U(t)$. If we enforce that $U(0) = I$ then its solution is given by
\begin{equation}
  U(t) = \lim_{r \rightarrow \infty} \prod_{j = 1}^r e^{-iH(t(j-1)/r)t/r}
\end{equation}
where we call $U(t)$ the time evolution operator of $H$ \cite{low2019hamiltoniansimulationinteractionpicture}. We will use the notation $\E(H,t) \coloneqq U(t)$ to denote the time-evolution operator at some fixed time with $\E(H) \coloneqq \E(H,T)$. The problem of computing this operator is called time-dependent Hamiltonian simulation. 

\begin{definition}[Time-Dependent Matrix Encoding]
  Let $H: [t_0,t_1] \rightarrow L(2^n)$ be Hermitian valued with 
  \begin{equation}
    \sup_{t \in [t_0,t_1]}||H(t)|| \leq \lambda > 0
  \end{equation}
  and integers $M > 0, a \geq 0$. We call some unitary $U \in L(M2^{n + a})$ a $(\lambda,M,a)$-matrix-encoding for $H$ if
  \begin{equation}
    (\bra{0}_a \otimes I_s)U(\ket{0}_a \otimes I_s) = \sum_{m = 0}^{M - 1}\ket{m}\bra{m} \otimes \frac{H(t_0 + (t_1 - t_0)m/M)}{\lambda}
  \end{equation}
\end{definition}

\begin{theorem}
  Let $F: [0,1] \rightarrow L(2^q)$ be continuous, differentiable and Hermitian valued. Fix $\epsilon > 0$, integer $r$, let $\tau = 1/r$, and suppose
  \begin{equation}
    \sup_{t \in [0,1]} ||F(t)|| \leq \lambda > 0, \quad \sup_{t \in [0,1]} ||\dot{F}(t)|| \leq D, \quad \tau \leq 1/2\lambda
  \end{equation}
  There exists some $M \in \mathcal{O}(\frac{1}{\lambda \epsilon}(D + \lambda^2))$ and $\eta \in \Omega(\frac{\epsilon^4}{r^2})$ such that if $F_j$ are $(\lambda,M,a_0)$-matrix encodings of $F|_{[(j - 1)\tau,\tau]}$ and $\overline{F}_j$ are unitaries in $L(M2^{q + a_0})$ with the property
  \begin{equation}
    ||\overline{F}_j - F_j|| < \eta
  \end{equation}
  then there exists a unitary $\overline{\E(F)}$ on $\mathcal{Q}^{q + a_1}$ such that
  \begin{equation}
    ||\overline{\E(F)}J_{a_1} - J_{a_1}\E(F)|| < \epsilon
  \end{equation}
  The circuit has the following costs:
  \begin{enumerate}
    \item $\poly(\log (1/\epsilon), r)$ total calls to $\overline{F}_j$.
    \item $\poly(q,a_0,\lambda, D, \log{(1/\epsilon)}, r)$ gates and qubits.
  \end{enumerate}
  \label{thm:simulation}
\end{theorem}

This is an adapted theorem from \cite{low2019hamiltoniansimulationinteractionpicture} whose proof can be found in Appendix \ref{app:sim_proof}.

\subsection{Strategy}
\label{section:strategy}
We can now overview the strategy for implementing the Hahn transform. Fix arbitrary rational choices for $\alpha,\beta \in \mathcal{R}$ and define $\Delta \alpha = \alpha - 1/2$ and $\Delta \beta = \beta - 1/2$. Note that we are slightly abusing notation and will continue doing so. Simply put, we will show that we can efficiently implement $H^{(1/2,1/2)}$ using a reduction to the Kravchuk transform whose efficient circuit is given by \cite{guan2026quantumkravchuktransformusing}. Then we can implement the translation operator in the real-orthogonal group, $H^{(\alpha,\beta)}(H^{(1/2,1/2)})^{-1}$, which brings $H^{(1/2,1/2)}$ to $H^{(\alpha,\beta)}$ for arbitrary parameters. The trick will be to equate this operator with the time-evolution operator of an efficiently simulateable Hamiltonian.

Let $\gamma: [0,1] \rightarrow \R^2, \gamma(t) = (\alpha(t),\beta(t))$ for smooth paths $\alpha(t),\beta(t)$. Define $H_\gamma(t) = H_{N}^{(\alpha(t),\beta(t))}$. Since the entries of the Hahn transform matrix are polynomial in $\alpha,\beta$ $H_\gamma(t)$ is also smooth and so the partial derivatives of $H_\gamma$ w.r.t $\alpha,\beta$ are well defined. We claim that the solution to the Schrodingers equation 
\begin{equation}
  i\dot V(t)  = \left[i\dot\alpha(t) \cdot (\partial_\alpha H_\gamma)(t) \cdot H_\gamma(t)^T + i\dot\beta(t) \cdot (\partial_\beta H_\gamma)(t) \cdot H_\gamma(t)^T\right]V(t)
\end{equation}
with initial condition $V(0) = I$ is $V(t) = H_\gamma(t)H_\gamma(0)^T$. Indeed, by the uniqueness of linear ODEs, it suffices to show that the proposed solution satisfies the ODE. Observe,
\begin{align}
  i\dot V(t) &= i\frac{d}{dt}(H_\gamma(t)H_\gamma(0)^T) \\ 
             &= \left[i\dot\alpha(t) \cdot (\partial_\alpha H_\gamma)(t) + i\dot\beta(t) \cdot (\partial_\beta H_\gamma)(t)\right] H_\gamma(0)^T \\ 
             &= \left[i\dot\alpha(t) \cdot (\partial_\alpha H_\gamma)(t) \cdot H_\gamma(t)^TH_\gamma(t) + i\dot\beta(t) \cdot (\partial_\beta H_\gamma)(t) \cdot H_\gamma(t)^T H_\gamma(t)\right] H_\gamma(0)^T \label{eq:identity} \\ 
             &= \left[i\dot\alpha(t) \cdot (\partial_\alpha H_\gamma)(t) \cdot H_\gamma(t)^T + i\dot\beta(t) \cdot (\partial_\beta H_\gamma)(t) \cdot H_\gamma(t)^T\right] V(t)
\end{align}
where we simply use the orthonormality of $H_\gamma(t)$ to insert the identity at equation \eqref{eq:identity}. Finally, $V(0) = H_\gamma(0)H_\gamma(0)^T = I$ and so the initial condition is satisfied. To show that the term in brackets is Hermitian, for fixed constants $a,b$ define
\begin{equation}
  G_\alpha(a,b) = (\partial_\alpha H^{(a,b)})(H^{(a,b)})^T, \quad G_\beta(a,b) = (\partial_\beta H^{(a,b)})(H^{(a,b)})^T
\end{equation}
\begin{equation}
  K_\alpha(a,b) = i G_\alpha, \quad K_\beta(a,b) = i G_\beta
\end{equation}
We will suppress the choice of $a,b$ in the notation when it is obvious from context. Differentiating the equation $HH^T = I$ gives $K_{\theta}^T = -iK_\theta$ for $\theta \in \{\alpha,\beta\}$ and so the Hamiltonian in our Schrodinger's equation is correctly Hermitian. 

We will now pick two smooth paths $\gamma_\alpha,\gamma_\beta$ with
\begin{equation}
  \gamma_\alpha(t) = (t\Delta \alpha + 1/2,1/2), \quad  \gamma_\beta(t) = (\alpha, t\Delta \beta + 1/2)
\end{equation}
and with these we define the two time-dependent Hamiltonians $F_\theta : [0,1] \rightarrow L(N)$
\begin{equation}
  F_\alpha(t) = \Delta \alpha K_\alpha(\lambda_\alpha(t)), \quad F_\beta(t) = \Delta \beta K_\beta(\lambda_\beta(t))
\end{equation}
and using these we get
\begin{equation}
  \E(F_\beta) \E(F_{\alpha}) H^{(1/2,1/2)} = (H_{\gamma_\beta}(1)H_{\gamma_\beta}(0)^T)(H_{\gamma_\alpha}(1)H_{\gamma_\alpha}(0)^T)H^{(1/2,1/2)} = H^{(\alpha,\beta)}
  \label{eq:5}
\end{equation}
Therefore, in this paper we will develop efficient circuits for each of the three terms on the left. By finding circuits for suitable matrix-encodings for different segments of $F_\theta$ we will be able to leverage theorem \ref{thm:simulation} to implement $\E(F_\theta)$. 

\section{Computing the Time-Evolution Operator}

In order to efficiently invoke the simulation theorem from section \ref{section:simulation} the theorem we are looking for is 

\begin{theorem}
  Fix $\theta \in \{\alpha,\beta\}$ with $\Delta\theta \neq 0$. Let $r,M \geq 1$ be powers-of-two, fix $1 \leq j \leq r$ and put
  \begin{equation}
    I_j = \left[\frac{j - 1}{r},\frac{j}{r}\right]
  \end{equation}
  For every $0 < \eta < 1$, there exists $\lambda_\theta \in \mathcal{O}_\mathcal{R}(q)$, circuit $\overline{F}_j$ on $\mathcal{Q}^{(\log_2 M) + q} \otimes \mathcal{Q}^{a_0}$, and a $(\lambda_\theta,M,a_0)$-matrix encoding of $F_{\theta}|_{I_j}$, $F_j$, such that 
  \begin{equation}
    ||\overline{F}_j - F_j|| < \eta
  \end{equation}
  where the $a_0$ and the number of gates used is
  \begin{equation}
    \poly_\mathcal{R}(q,b,\log r,\log M,\log(1/\eta))
  \end{equation}
\label{thm:matrix-encoding}
\end{theorem}

The content of this section will be to prove this theorem and use it to simulate $F_\theta$. In order to prove this, we will use a convenient decomposition of $K_\theta(x)$ at a particular choice of parameters $x = (\alpha,\beta) \in \mathcal{R}$. For $1 \leq k \leq N$ , $0 \leq n \leq N - k$ define  
\begin{equation}
  \omega_{n,k}^\theta(x) = 2k(G_\theta(x))_{n + k,n}, \quad W_k = \sum_{n = 0}^{N - k} \omega_{n,k}^\theta(x) \ket{n + k}\bra{n}
\end{equation}
Using the skew-symmetry of $G_\theta(x)$ we get
\begin{equation}
  K_\theta(x) = \frac{i}{2} \sum_{k = 0}^{N} \frac{(W_k - W_{k}^\dagger)}{k}
\end{equation}
The usefulness of this will be made clear in subsection \ref{section:matrix-encoding}. In the next section, we will find an explicit formula for $(G_\theta(x))_{nm}$ (and thus $\omega_{n,k}^\theta(x)$). This will allow as to bound the operator norm of $K_\theta$ and $\dot{K}_\theta$ and get a classically efficient circuit which computes the individual matrix entires as a function of $n,m,x$. If we can efficiently prepare an ancilla state in a superposition over all desired parameter pairs and matrix indices (encoded in the computational basis states) then we can use our classical circuit in "parallel" to compute all $\mathcal{O}(N^2)$ matrix entries.

\subsection{Explicit Parameter Generators and Bounds}

Using $x = (\alpha,\beta)$ from above, and define $s = \alpha + \beta$.  We will obtain the matrix entry formula at this choice of parameters i.e. $(G_\theta(x))_{nm}$. To do so, we will use \cite{urn:nbn:de:hebis:34-2014071645714} Corollary 2.16 which computes the parameter derivates of the Hahn polynomials and expresses this in the Hahn basis. Define the positive sequences, $r_{n}^\alpha,r_{n}^\beta$ up to an arbitrary common factor for each sequence, by 
\begin{equation}
  \left(\frac{r_{n + 1}^\alpha}{r_{n}^\alpha}\right)^2 = \frac{(2n + s + 3)(n + \beta + 1)(n + 1)(N - n)}{(2n + s + 1)(n + \alpha + 1)(n + s + 1)(N + n + s + 2)}
\end{equation}
\begin{equation}
  \left(\frac{r_{n + 1}^\beta}{r_{n}^\beta}\right)^2 = \frac{(2n + s + 3)(n + \alpha + 1)(n + 1)(N - n)}{(2n + s + 1)(n + \beta+ 1)(n + s + 1)(N + n + s + 2)}
\end{equation}
Note that these two are equivalent up to swapping $\alpha$ and $\beta$.

The proofs of the next three Theorems can be found in Appendix \ref{app:explicit_bound}.
\begin{theorem}
  For $n > m$,
  \begin{equation}
    (G_\alpha(x))_{nm} = \frac{r_{n}^\alpha}{2r_{m}^{\alpha}}\frac{2m + s + 1}{(n - m)(n + m + s + 1)}
  \end{equation}
  \begin{equation}
    (G_\beta(x))_{nm} = \frac{(-1)^{n - m}r_{n}^\beta}{2r_{m}^{\beta}}\frac{2m + s + 1}{(n - m)(n + m + s + 1)}
  \end{equation}
  Their diagonal entries are $0$ and their upper triangles are determined by skew symmetry.
  \label{thm:explicit_formula}
\end{theorem}

Theorem \ref{thm:explicit_formula} gives an explicit formula for $(G_\theta(x)_{nm}$ but in the form written, computing the formula using the telescoping product of $\frac{r_{j + 1}^\theta}{r_{j}^\theta}$ takes $\mathcal{O}(N)$ terms and so is not efficient. A couple simplifications give a closed form formula. 
\begin{lemma}
  For $n > m$,
  \begin{multline}
    \left(\frac{r_{n}^\alpha}{r_{m}^\alpha}\right)^2 = \frac{2n + s + 1}{2m + s + 1}\frac{\Gamma(n + \beta + 1)\Gamma(m + \alpha + 1)}{\Gamma(m + \beta + 1)\Gamma(n + \alpha + 1)} \\ 
    \times \frac{\Gamma(n + 1)\Gamma(m + s + 1)\Gamma(N - m + 1)\Gamma(N + m + s + 2)}{\Gamma(m + 1)\Gamma(n + s + 1)\Gamma(N - n + 1)\Gamma(N + n + s + 2)}
    \label{lem:closed_form}
  \end{multline}
  The ratio for $\beta$ is given by swapping $\alpha$ and $\beta$. 
\end{lemma}

Using these formulas, we get the following bounds.

\begin{theorem}
  For fixed $\mathcal{R}$ there is a constant $C_\mathcal{R}$, independent of $N,m,k$ and $x \in \mathcal{R}$ such that for all $0 \leq m \leq N$ and $0 \leq k \leq N - m$,
  \begin{equation}
    2|\omega_{m,k}^\theta(x) | \leq C_\mathcal{\mathcal{R}}
    \label{eq:quantity}
  \end{equation}
  \begin{equation}
    2|\partial_\nu \omega_{m,k}^\theta(x) | \leq C_\mathcal{R} \mathcal{O}(q), \quad \theta,\nu \in \{\alpha,\beta\}
    \label{eq:quantity_derivative}
  \end{equation}
  Consequently,
  \begin{equation}
    2||K_\theta(t)|| \leq C_\mathcal{R} \mathcal{O}(q) , \quad 2||\partial_\nu \dot{K}_\theta(t)|| \leq C_\mathcal{R} \mathcal{O}(q^2)
  \end{equation}
  for all $t$.
  \label{thm:bound}
\end{theorem}

The extra factor of $2$ is chosen for convenience. Note that $C_\mathcal{R}$ depends on the choice of $\mathcal{R}$ made in the beginning.

\subsection{Computing the Hamiltonian Matrix Encoding}
\label{section:matrix-encoding}

We now construct the matrix-encoding in Theorem \ref{thm:matrix-encoding}. Fix $\theta \in \{\alpha,\beta\}$ and let $r,M \geq 1$ be powers-of-two. Fixing $1 \leq j \leq r$, define the interval 
\begin{equation}
  I_j = \left[\frac{j - 1}{r},\frac{j}{r}\right]
\end{equation}
we are looking for a circuit which $\eta$-approximates a $(\lambda_\theta,M,a_0)$-matrix-encoding for $F|_{I_j}$ where $\lambda_\theta \in \mathcal{O}_\mathcal{R}(q)$ and $a_0 \in \poly_\mathcal{R}(q,b,\log(r),\log(M),\log(1/\eta))$. We will build the circuit on a domain with decomposition
\begin{equation}
\mathcal{Q} = \mathcal{Q}_{m}^{(\log_2 M)} \otimes \mathcal{Q}_{n}^q \otimes \mathcal{Q}_{k}^q \otimes \mathcal{Q}_{x}^p \otimes \mathcal{Q}_{d}^1 \otimes \mathcal{Q}_{f}^1 \otimes \mathcal{Q}_{a}^a 
\end{equation}
where $p,a = \poly(q,b,\log r,\log M,\log (1/\eta))$ will be chosen later. Setting $a_0 = q + p + 1 + 1 + a$ gives the desired bound on $a_0$. We will define some unitaries on this space and label by the spaces on which they act non-trivially and define them to act as the identity on the unlabeled spaces or unspecified inputs. First define the block-diagonal unitaries $S^{+}_{k,x,n,f,a}$, $S^{-}_{k,x,n,f,a}$ such that
\begin{equation}
  S_{k,x,n,f,a}^{+} : \ket{k}\ket{x}\ket{n}\ket{0}\ket{0} \mapsto \ket{k}\ket{x}\ket{n + k}\left(\frac{\omega_{n,k}^{\theta}(x)}{C_\mathcal{R}} \ket{0} + \sqrt{1 - \frac{\omega_{n,x}^\theta(x)^2}{C_\mathcal{R}^2}}\ket{1}\right)\ket{0}
\end{equation}
\begin{equation}
  S_{k,x,n,f,a}^{-} : \ket{k}\ket{x}\ket{n}\ket{0}\ket{0} \mapsto \ket{k}\ket{x}\ket{n - k}\left(\frac{\omega_{n,k}^{\theta}(x)}{C_\mathcal{R}} \ket{0} + \sqrt{1 - \frac{\omega_{n,x}^\theta(x)^2}{C_\mathcal{R}^2}}\ket{1}\right)\ket{0}
\end{equation}
For $k = 0$ or $k + n > N$ define $\omega_{n,k}^\theta(x) = 0$.  If we fix parameter pair $x \in \mathcal{R}$ and $1 \leq k \leq N$ then we have 
\begin{equation}
  (I_n \otimes \bra{k}\bra{x}\bra{0}\bra{0})S_{k,x,n,f,a}^{+}(I_{n} \otimes \ket{k}\ket{x}\ket{0}\ket{0}) = \frac{W_k(x)}{C_\mathcal{R}}
  \label{eq:4}
\end{equation}
and $S_{k,x,n,f,a}^{-}$ gives $\frac{W^\dagger}{C_{\mathcal{R}}}$. To implement these unitaries we will use the following Lemma. 
\begin{lemma}
  Let $p_1 > 0$ and $0 \leq k,n \leq 2^q$ be integers and let $x \in \mathcal{R}$ be a parameter pair specified using $p_0$ bits. Define 
  \begin{equation}
    a_{k,n,x} = 
    \begin{cases}
      \arccos{\frac{2\omega_{n,k}^\theta(x)}{C_\mathcal{R}}} & \text{ If $n + k \leq N$} \\ 
      \pi & \text{ Otherwise}
    \end{cases}
  \end{equation}
  to be a bitstring truncated after the first $p_1$ bits. There exists a classical reversible circuit which computes the map
  \begin{equation}
    (k,n,x,0) \mapsto (k,n,x,\tilde{a}_{k,n,x}), \quad |\tilde{a}_{k,n,x} - a_{k,n,x}| < 2^{-p_1}
  \end{equation}
  using $\poly(q,p_0,p_1)$ gates and ancilla bits.
  \label{lem:classical}
\end{lemma}
\begin{proof}
If $n+k>N$, compute $\pi$ to the required precision. Otherwise,
the gamma-ratio formula for $(r_{n+k}^{\theta}/r_n^{\theta})^2$ from Lemma \ref{lem:closed_form}
expresses $L=\log|\omega_{n,k}^{\theta}(x)|$ as a sum and difference
of a constant number of logarithms and log-gamma values. Their
arguments have $O(q+p_0)$-bit descriptions, are bounded away from
zero on $\mathcal R$, and are at most $2N+O_{\mathcal R}(1)$.
Thus each log-gamma value has $O_{\mathcal R}(q+1)$ integer bits,
and $L$ can be computed to absolute error $2^{-p}$ in
$\operatorname{poly}_{\mathcal R}(q,p_0,p)$ time
\cite[Section~3, Algorithm~4]{johansson2023gamma}.

Put $u=\omega_{n,k}^{\theta}(x)/C_{\mathcal R}$. Since
$e^L/C_{\mathcal R}=|u|\le 1/2$, exponentiating and restoring
the known sign gives $u$ to absolute error $O(2^{-p})$.
Clip this approximation to $[-1/2,1/2]$. On this interval,
$|(2\arccos)'|\le 4/\sqrt{3}$, so the elementary-function
algorithms of \cite{brent1976elementary} give the angle to
absolute error $O(2^{-p})$. Choosing $p=p_1+O_{\mathcal R}(1)$
and rounding to $p_1$ fractional bits gives
$|\widetilde a_{k,n,x}-a_{k,n,x}|\le 2^{-p_1}$.
\end{proof}

With this we can get a $\xi$-approximation of $S^+,S^-$. 
\begin{lemma}[Computing the Shift]
  For every $0 < \xi < 1$ there exists a circuit $\overline{S}^+$ on $\mathcal{Q}$ such that 
  \begin{equation}
    ||\overline{S}^+ - S_{k,x,n,f,a}^+|| < \xi
  \end{equation}
$\overline{S}^+$ uses $\poly(q,b,\log(1/\xi))$ gates. The same can be done for $S_{k,x,n,f,a}^-$
  \label{lem:shift}
\end{lemma}
\begin{proof}
  We can pick $p_1 \in \mathcal{O}(\log(1/\xi)$ such that $2^{-p} < \xi$. The algorithm goes as follows: 
  \begin{enumerate}
    \item Using Lemma \ref{lem:classical} compute $a_{k,n,x}$ exactly into $\mathcal{Q}_a$
    \item Conditioned on this state, rotate $\mathcal{Q}_f$ so that its state reads $\cos(a_{k,n,x}/2)\ket{0} + \sin(a_{k,n,x}/2)\ket{1}$
    \item Uncompute $Q_a$ exactly using the adjoint of step 1.
    \item Exactly compute the map $\ket{k}\ket{x}\ket{n} \mapsto \ket{k}\ket{x}\ket{(n + k) \mod 2^q}$
  \end{enumerate}
  Each of the steps can be done using $\poly(q,b,\log(1/\xi))$ gates and so we get the desired result. To get $S_{k,x,n,f,a}^-$ simply perform a subtraction instead.
\end{proof}

Next, we want a way to apply a linear combination of $W_k/C_\mathcal{R}$ with the correct weights. Defining $C_\chi = \sum_{k = 1}^N 1/k \in \mathcal{O}(\log N)$ \cite{villarino2005sharpboundsharmonicnumbers} to be the $N$th Harmonic number,  define the unitary $P^{\chi}_{k,a}$:
 \begin{equation}
   P^{\chi}_{k,a} : \ket{0}\ket{0} \mapsto{} \left(\frac{1}{\sqrt{C_\chi}} \sum_{k = 1}^N \frac{1}{\sqrt{k}}\ket{k}\right)\ket{0} \coloneqq \ket{\chi}\ket{0}
 \end{equation}
 Using \cite{lemieux2024sampling}, which gives circuits to prepare power-law states with coefficients proportional to $1/x^\beta$ for $\beta > 0$, we can get a $\xi$-approximation $\overline{P}^\chi$ using $\poly(q,\log(1/\xi))$ gates and qubits. 

Lastly, we want to compute $F_\theta$ at times
\begin{equation}
    t_m = \frac{j - 1}{r} + \frac{m}{Mr}
\end{equation}
for $0 \leq m \leq M - 1$. Since the parameters at each of these times is affine linear in $m$ with a rational constant term, we can reversibly and exactly compute the map 
\begin{equation}
  T_{m,x,a} : \ket{m}\ket{0}\ket{0} \mapsto \ket{m}\ket{\lambda_\theta(t_m)}\ket{0}
\end{equation}
using $\poly(\log(M),\log(r),b)$ gates. Moreover, we can also pick $p \in \poly(\log(M),\log(r),b)$ which bounds the number of qubits needed in the $x$ register. Lastly define, 
\begin{equation}
  \text{INIT}_{k,d,a} \coloneqq P \otimes iZH_{d}
\end{equation}
where $H_d$ is the Hadamard on register $d$. Using these, we complete the proof of the matrix-encoding.

\begin{proof}[Proof of Theorem \ref{thm:matrix-encoding}] 
  We will assume $\Delta \theta > 0$ since a small modification to the circuit handles the other case. We will use the choice $\lambda_\theta = \Delta \theta C_\mathcal{R} C_\chi \in \mathcal{O}(q)$. Recall that in the ideal case we want some circuit $F_j$ on $\mathcal{Q}$,
  \begin{align}
    (I \otimes \bra{0})F_j(I \otimes \ket{0}) &= \sum_{m = 0}^{M - 1} \ket{m}\bra{m} \otimes \frac{\Delta \theta K_\theta(\gamma_\theta(t_m))}{|\Delta \theta|C_\mathcal{R} C_\chi}\\ &= \sum_{m = 0}^{M - 1} \left(\ket{m}\bra{m} \otimes \frac{i}{2C_\mathcal{R}C_\chi} \sum_{k = 1}^N \frac{W_k(\gamma(t_m)) - W^{\dagger}_k(\gamma(t_m))}{k}\right)
    \label{eq:3}
  \end{align}
  We will first construct the circuit assuming ideal access to the operators above and then show that replacing with $\xi$-approximates suffices. Our circuit $F_j$ becomes:
  \begin{enumerate}
    \item Apply $T_{m,x,a}$
    \item Apply $\text{INIT}_{k,d,a}$
    \item Apply $\ket{0}\bra{0}_d \otimes S_{k,x,n,f,a}^+ + \ket{1}\bra{1}_d \otimes S_{k,x,n,f,a}^-$
    \item Apply $\text{INIT}^\dagger$ 
    \item Apply $T_{m,x,a}^\dagger$
  \end{enumerate}
  Observe, 
  \begin{equation}
    \text{INIT}_{k,d}T_{m,x}(I_{m,n} \otimes \ket{0}_{k,x,f,d}) = \sum_{m,n} \left(\ket{mn}\bra{mn} \otimes \frac{i}{\sqrt{2C_\chi}}\sum_{k} \frac{1}{\sqrt{k}}(\ket{k}\ket{0}_d - \ket{k}\ket{1}_d)\ket{\gamma(t_m)}_x\right)\ket{0}_{f,a}
  \end{equation}
  Applying the controlled shift followed by the adjoint of the above operator gives the desired result (this can be seen by using equation \eqref{eq:4} and comparing with equation \eqref{eq:3}).  Now we show that replacing each step with an approximation suffices. Pick $0 < \eta < 1$. We will replace all calls with $\eta/6$ approximations as given by Lemmas \ref{lem:shift}, (we can compute $\text{TIME}$ and its adjoint  exactly). By Lemma \ref{lem:adjoint_control}, $\overline{\text{HARM}}^\dagger$ is an $\eta/6$ approximation for $\text{HARM}_{k,a}^\dagger$ and likewise for controlled calls and the other operators. By Lemma \ref{lem:product_clean} we get that composing these operations only increases the error additively and so the error of the whole algorithm is at most $\eta$.
\end{proof}

Using the matrix-encoding lemma and simulation theorem from earlier, we can simulate $F_\theta$ efficiently. 

\begin{theorem}
  Let $\theta \in \{\alpha,\beta\}$ and fix $0 < \epsilon < 1/2$. Then, there exists a circuit $\overline{\E(F_\theta)}$ on $\mathcal{Q}^{q} \otimes \mathcal{Q}^{a}$ such that 
  \begin{equation}
    ||\overline{\E(F_\theta)}J_a - J_a\E(F_\theta)|| < \epsilon
  \end{equation}
  where $a$ and the number of gates is 
  \begin{equation}
    \poly_\mathcal{R}(q, b, \log 1/\epsilon)
  \end{equation}
  \label{thm:time-evolution}
\end{theorem}
\begin{proof}
  We will provide the proof for $\theta = \alpha$; the other case is the same. From Theorem \ref{thm:bound} and the fact that $C_\chi \in \mathcal{O}(\log N)$ we have
  \begin{equation}
    \sup_{t} ||F_{\alpha}(t)|| \leq \lambda = |\Delta \alpha| C_\mathcal{R} C_\chi \in \mathcal{O}_\mathcal{R}(q), \quad \sup_{t} ||\dot{F}_{\alpha}(t)|| \leq D \in \mathcal{O}_\mathcal{R}(q)
  \label{eq:bound}
  \end{equation}
  Choose the smallest power-of-two for $r$,$M$ such that $r > 2|\Delta \alpha| C_\mathcal{R} C_\chi$ and $\eta \in \Omega(\frac{\epsilon^4}{r^2})$ such that $M,\eta$ satisfy the requirements of Theorem \ref{thm:simulation}. Theorem \ref{thm:matrix-encoding} gives unitaries $\overline{F}_j$ on $\mathcal{Q}^{\log_2(M) + q} \otimes \mathcal{Q}^{a_0}$ such that  
  \begin{equation}
    ||\overline{F}_j - F_j|| < \eta
  \end{equation}
  where the number of gates and $a_0$ is $\poly(q,b,\log r,\log M,\log(1/\eta))$. By equation \ref{eq:bound}, $r \in \mathcal{O}_\mathcal{R}(q)$ and $M \in \poly(q,1/\epsilon)$. By our lower bound on $\eta$ we have that $\log(1/\eta) \in \poly(q,\log(1/\epsilon))$ and so can express the bound on gates and ancillas in $\overline{F}_j$ as $\poly(q,b,\log(1/\epsilon))$. Theorem \ref{thm:simulation} now gives a circuit for $\overline{\E(F_\theta)}$ that uses
  \begin{enumerate}
    \item $\poly(\log (1/\epsilon))$ total calls to $\overline{F}_j$.
    \item $\poly(q,a_0,\lambda, D, \log{(1/\epsilon)}, r)$ gates and qubits.
  \end{enumerate}
  Combining this with our bounds on $\overline{F}_j$ and $a_0$ gives the desired result. 
\end{proof}

\section{Computing $H^{(1/2,1/2)}$}

To complete the plan from Section \ref{section:strategy} want to find an efficient circuit for $H^{(1/2,1/2)}$. We will prove the following theorem:
\begin{theorem}
  Let $0 < \epsilon < 1/2$. There exists a circuit $\overline{H}^{(1/2,1/2)}$ on $Q^{q} \otimes Q^{a}$ such that 
  \begin{equation}
    ||\overline{H}^{(1/2,1/2)}J_a - J_aH^{1/2,1/2}_N|| < \epsilon
  \end{equation}
  where $a$ and the number of gates is $\poly(q, \log(1/\epsilon))$. 
  \label{thm:reference}
\end{theorem}
The plan will be to utilize a connection between the Kravchuck and Hanh polynomials at this choice of parameters. For each $n,x \in [[N]]$ we define the Kravchuck polynomials to be 
\begin{equation}
  K_n(x;p,N) = {}_2 F_1 \left(\substack{-n, -x\\-N}; 1/p\right)
\end{equation}
with weight and squared norm 
\begin{equation}
  \omega_{x}^K = \binom{N}{x}p^{x}(1 - p)^{N - x}, \quad h_{n}^K = \sum_{x = 0}^N \omega_{x}^K K_n(x)^2
\end{equation}
and with these the $(N + 1) \times (N + 1)$ real orthogonal Kravchuck transform, $K$ becomes 
\begin{equation}
  (U_{K}^{p,N})_{n,x} = \sqrt{\frac{\omega_K(x)}{h_K(n)}}K_n(x;p,N) = \sqrt{\omega_{K}(x)\left(\frac{p}{1 - p}\right)^n\binom{N}{n}}K_n(x)
\end{equation}
It will be helpful to use a generating function for the Kravchuck polynomials. Define
\begin{equation}
  G_x(t) = \sum_{n = 0}^N K_n(x;p,N) = (1 + t)^{N - x}\left(1 - \frac{1 - p}{p}\right)^x
\end{equation}
A proper analysis of the Kravchuck polynomials and their properties will be is covered in the Appendix \ref{app:polynomials}. One which we will repeatedly make use of is the reflection symmetry in the polynomials and its weight. 

\begin{lemma}
  Let $N \in \Z_{\geq 0}$. Then for all $n \in [[N]]$, 
  \begin{equation}
    \omega^K_{N - x} = \omega^K_x
  \end{equation}
  and
  \begin{equation}
    K_n(N - x;1/2,N) = (-1)^nK_n(x;1/2,N)
  \end{equation}
  \label{lem:reflection_sym}
\end{lemma}

The following lemma based on \cite{koornwinder2018quadratictransformationsorthogonalpolynomials} makes precise the connection between the Kravchuck and Hahn polynomials. Let $N \geq 1$ and let $d = N + 1$.
\begin{lemma}
  For all $n,x\in[[N]]$,
  \begin{equation}
      \sqrt{2}\sqrt{\frac{\omega^K_{d-x-1}}{h^K_{2n+1}}}\,
      K_{2n+1}\!\left(d-x-1;\tfrac12,2d\right)
      =
      (-1)^n\sqrt{\frac{\omega_n}{h_x}}\,
      Q_x\!\left(n;\tfrac12,\tfrac12,N\right)
  \end{equation}
  \label{lem:krav_to_hahn}
\end{lemma}

\begin{proof}
  The dual Hahn polynomial $R_n$ is the degree-$n$ polynomial in
  $\lambda(x)=x(x+\alpha+\beta+1)$ satisfying
  \begin{equation}
    R_n(\lambda(x);\alpha,\beta,N)=Q_x(n;\alpha,\beta,N)
    \label{eq:dual-hahn-duality}
  \end{equation}
  At $\alpha=\beta=1/2$, we have $\lambda(x)=(x+1)^2-1$.
  Thus Koornwinder's quadratic transformation
  \cite[Example~2.13, Eq.~(2.39)]{koornwinder2018quadratictransformationsorthogonalpolynomials}
  at $u=-(x+1)$ gives, 
  \begin{equation}
    K_{2n+1}(d-x-1)
    =(x+1)c_n R_n(x(x+2))
    =(x+1)c_n Q_x(n),
    \qquad
    c_n=\frac{(\tfrac32)^{\overline n}}
             {d\,(-d+\tfrac12)^{\overline n}}
    \label{eq:odd-kravchuk-hahn}
  \end{equation}

  Let $v_n(x)$ denote the left-hand side of the claimed identity and let $(v_n(x))_{n,x=0}^N$ be a square matrix. By symmetry of the odd Kravchuck polynomials from Lemma \ref{lem:reflection_sym} taking the inner product between two odd polynomials on the first half of the domain lattice maintains orthogonality. Similarly, the squared norm on the first half is $1/2$ and so with the factor $\sqrt{2}$ the square matrix is orthonormal. Therefore, $(v_n(x))_{n,x=0}^N$ has orthonormal columns and rows. 

  By \eqref{eq:odd-kravchuk-hahn}, $v_n(x)=a_xb_nQ_x(n)$, where
  $a_x=(x+1)\sqrt{\omega^K_{d-x-1}}>0$ and
  $b_n=c_n\sqrt{2/h^K_{2n+1}}$ has sign $(-1)^n$.
  Since $Q_0=1$, orthogonality to column $0$ gives
  \[
    \sum_{n=0}^N b_n^2 Q_x(n)=0,\qquad 1\leq x\leq N
  \]
  The Hahn weights $\omega_n$ satisfy the same equations. These $N$
  equations are independent by Hahn orthogonality, so their nullspace
  is one-dimensional. Hence $b_n^2=c\,\omega_n$ for some $c>0$.
  Finally, the squared norm of column $x$ gives
  \[
    1=c\,a_x^2\sum_{n=0}^N\omega_n Q_x(n)^2=c\,a_x^2h_x
  \]
  Thus $a_xb_n=(-1)^n\sqrt{\omega_n/h_x}$, as claimed.
\end{proof}

Additionally, we will utilize an efficient Kravchuck transform from \cite{guan2026quantumkravchuktransformusing}.  
\begin{theorem}
Fix $0 < \epsilon < 1/2$ and let $N \geq 1$ be an integer. Then, there exists a circuit $\overline{U}_{K}^{1/2,N}$ on $Q^{\ceil{\log_2(N)}} \otimes \mathcal{Q}^a$ such that 
  \begin{equation}
    ||\overline{U}_{K}^{1/2,N}J_a - J_aU_{K}^{1/2,N}|| < \epsilon
  \end{equation}
  where $a$ and the number of gates is $\poly(\log(N),\log(1/\epsilon))$.
  \label{thm:kravchuck}
\end{theorem}

\subsection{The Reduction}

We will now build the reduction circuit. Throughout, we will suppress parameters using $H$ to denote $H_{N}^{(1/2,1/2)}$ and $U_K$ to denote $U_{K}^{(1/2,2d)}$. Likewise we will use $Q_n(x) = Q_n(x;\frac{1}{2},\frac{1}{2},N)$ and $K_n(x) = K_n(x;1/2,2d)$. Define isometries $A,B^T : \C^{d} \rightarrow \C^{2d + 1}$ and $Z : \C^{d} \rightarrow \C^{d}$ as
\begin{equation}
  A\ket{x} = \frac{\ket{d - 1 - x} - \ket{d + 1 + x}}{\sqrt{2}}, \quad B^T\ket{n} = \ket{2n + 1}, \quad Z\ket{n} = (-1)^n\ket{n}
\end{equation}

\begin{lemma}
  The following identity holds exactly:
  \begin{equation}
    H = A^T U_{K}^T B^T Z
  \end{equation}
  Moreover, $\im (U_{K}^T B^T Z) \subseteq \im A$. 
  \label{lem:exact}
\end{lemma}

\begin{proof}
 Let $0 \leq x \leq N$ be arbitrary and observe that 
  \begin{equation}
    ZH^T\ket{x} = \sum_{x = 0}^N (-1)^n\sqrt{\frac{\omega_x}{h_n}}Q_x(n)\ket{n}
  \end{equation}
  If we compute the same with $BU_KA$ we get 
  \begin{equation}
    BU_KA\ket{x} = B\sqrt{\frac{1}{2}}\left(\sum_{n = 0}^{2d} \sqrt{\frac{\omega_{d - x - 1}^K}{h_{n}^K}}K_n(d - x - 1)\ket{n} - \sum_{n = 0}^{2d} \sqrt{\frac{\omega_{d + x + 1}^K}{h_{n}^K}}K_n(d + x + 1)\ket{n}\right)
  \end{equation}
  Using the reflection symmetry from Lemma \ref{lem:reflection_sym} we get that the odd terms in the sums add the even ones cancel and so
  \begin{equation}
    BU_KA\ket{x} = B\sqrt{\frac{1}{2}}\left(\sum_{n = 0}^{d - 1}2 \sqrt{\frac{\omega_{d - x - 1}^K}{h_{2n + 1}^K}} K_{2n + 1}(d - x - 1)\ket{2n + 1}\right) = \frac{2}{\sqrt{2}} \sum_{n = 0}^{d - 1} \sqrt{\frac{\omega_{d - x - 1}^K}{h_{2n + 1}^K}} \ket{n}
  \end{equation}
  Using $d - 1 = N$ and Lemma \ref{lem:krav_to_hahn} we get $BU_KA = ZH^T$. Transposing, multiplying both sides by $Z$ and utilizing $Z^2 = I$ gives the desired identity. 

  To get the image containment pick an arbitrary state $\ket{n}$. Then $U_{K}^T B^T Z\ket{n}$ is a state with amplitudes proportional to an odd Kravchuck polynomial. By symmetry the amplitude on $\ket{d - x - 1}$ is equal with opposite sign to the amplitude on $\ket{d + x + 1}$ and so the state is in the image of $A$. 
\end{proof}

Since $A$ and $B^T$ are isometries rather than unitary, we will finish the reduction by showing that extending them to unitaries preserves the lemma above and that both can be implemented efficiently. 

\begin{proof}[Proof of Theorem \ref{thm:reference}]
  Pick $0 < \epsilon < 1/2$. Let $\overline{U}_{K}^{(1/2,2d)}$ on $\mathcal{Q}^{a}$ be the $\epsilon$-approximate Kravchuck transform given by Theorem \ref{thm:kravchuck}. We can extend $A$,$B^T$ to be unitaries with domain $\C^{2d + 1}$ as follows:
  \begin{equation}
    \overline{B}^T\ket{n} =
    \begin{cases}
      \ket{2n + 1} & \text{ If $n \leq d - 1$} \\ 
      \ket{2(n - d)} & \text{Otherwise}
    \end{cases}, \quad \overline{A}\ket{n} = 
    \begin{cases}
      \frac{\ket{d - x - 1} - \ket{d + x + 1}}{\sqrt{2}} & \text{If $x \leq d - 1 $} \\ 
      \frac{\ket{2d - x} + \ket{x}}{\sqrt{2}} & \text{If $d < x$}  \\
      \ket{d} & \text{Otherwise}
    \end{cases}
  \end{equation}
  \begin{equation}
    \overline{Z}\ket{n} = (-1)^n \ket{n}
  \end{equation}
  Let $J : \C^{d} \hookrightarrow{} \C^{2d + 1}$ be the canonical inclusion. Using the fact that $\im (U_{K}^T B^T Z^T) \subseteq \im A$ we get that the extensions maintain Lemma \ref{lem:exact} i.e $JH = \overline{A}^T U_{K}^T \overline{B}^T \overline{Z}J$. Next we create circuits for these extensions on $\mathcal{Q}^a$. 
  \begin{enumerate}
    \item $\overline{B}^T$ is simply an invertible classical function on the state labels using $\mathcal{O}(\log N)$ operations and so can be implemented efficiently. 
    \item $\overline{Z}$ is $I^{a - 1} \otimes \sigma_Z$ (assuming the least significant qubit is last)
    \item $\overline{A}$ Can be implemented by using the following algorithm: 
      \begin{enumerate}
        \item If $x = d$: Return. Else If $x \leq d - 1$: prepare an ancilla qubit in $\ket{0}$. Else: prepare an ancilla bit in $\ket{1}$ and perform the shift $\ket{x} \mapsto \ket{d - x}$
      \item Apply a Hadamard to the ancilla to get 
        \begin{equation}
          \ket{0} \mapsto \frac{1}{\sqrt{2}}(\ket{0} - \ket{1}), \quad \ket{1} \mapsto \frac{1}{\sqrt{2}}(\ket{0} + \ket{1})
        \end{equation}
      \item Apply the map
        \begin{equation}
          (x,z) \mapsto 
          \begin{cases}
            (d - x - 1, 0) & \text{ If $z = 0$} \\  
            (d + x + 1, 0) & \text{ If $z = 1$}
          \end{cases}
        \end{equation}
        Note that this map is invertible as written and naturally uncomputes. 
      \end{enumerate}
  \end{enumerate} 
  Since each of these circuits is exact, composing with $\overline{U}_{K}^{(1/2,N)}$ gives an $\overline{H}$ to error $\epsilon$. 
\end{proof}

\subsection{Putting it Together}

We can now finish proving the theorem we set out to prove. 

\begin{proof}[Proof of Theorem \ref{thm:main}]
  Pick $0 < \epsilon < 1/2$. Prepare $\overline{H}_{N}^{(1/2,1/2)}$,$\overline{\E(F_\alpha)}$, and $\overline{\E(F_\beta)}$ to error $\epsilon/3$ on $\mathcal{Q}^q \otimes \mathcal{Q}^a$ using Theorems \ref{thm:reference} and Theorem \ref{thm:simulation}. Padding each of these with the identity so that they all act on the same space, we can use Lemma \ref{lem:product_clean} and equation \eqref{eq:5} to get
  \begin{equation}
    ||\overline{\E(F_\alpha)}\overline{\E(F_\beta)}\overline{H}_{N}^{(1/2,1/2)}J_a - J_aH_{N}^{(\alpha,\beta)}|| < \epsilon
  \end{equation}
Since each of the intermediate circuits have costs $\poly(q,b,\log(1/\epsilon))$ we get the desired result.
\end{proof}

\section*{Acknowledgements}

N. B. is supported by Northeastern University Department of Physics, Brookhaven National Laboratory, and the U.S. Department of Energy GENESIS grant, AI-Driven Decoding for Next-Generation Topological Codes. Some ideas and proofs in this document where developed with assistance from recent GPT models. However, all writing in this document was produced by its human authors after verifying correctness.

\bibliographystyle{alphaurl}
\bibliography{references}

\appendix{}

\section{Matrix Norm Properties}

In this section we cover properties of the operator norm which get used throughout the paper. 

\begin{lemma}
  Let $A_i,B_i$ be sequences of linear operators. Then, for all positive integers $L$,
  \begin{equation}
    \left|\left|\prod_{j = 1}^L A_j - \prod_{j = 1}^L B_j\right|\right| \leq \sum_{k = 1}^L \left(\prod_{j = 1}^{k - 1}||A_j||\right)||A_k - B_k||\left(\prod_{j = k + 1} ||B_j||\right)
  \end{equation}
  \label{lem:product_clean}
\end{lemma}
\begin{proof}
  Define $C^{(j)} = A_1\dots A_j B_{j + 1} \dots B_{L}$. With this, by telescoping the middle sum, we can write 
  \begin{equation}
    \left|\left|\prod_{j = 1}^L A_j - \prod_{j = 1}^L B_j\right|\right| = \left|\left|\sum_{j = L}^1 C^{j} - C^{j - 1}\right|\right| \leq \sum_{j = L}^1 ||C^{j} - C^{j - 1}||
  \end{equation}
  Each $C^{j} - C^{j - 1}$ term has the form $A_1 \dots A_{j - 1}(A_{j} - B_{j})B_{j + 1} \dots B_{L}$ and since the operator norm is sub-multiplicative we get the desired result.
\end{proof}

\begin{lemma}
  Let $J$ be an isometry and let $W,V$ be unitaries on its domain and codomain respectively. If $||J^\dagger V J - W|| < \epsilon$ then,
  \begin{equation}
    ||VJ - JW|| < \sqrt{2 \epsilon}
  \end{equation}
  \label{lem:compress_to_clean}
\end{lemma}
\begin{proof}
Let $E=J^\dagger VJ-W$. Since $J^\dagger J=I$ and $V,W$ are
unitary, expanding the product gives
\begin{align*}
    (VJ-JW)^\dagger(VJ-JW)
    &= 2I-W^\dagger J^\dagger VJ-(J^\dagger VJ)^\dagger W \\
    &= -W^\dagger E-E^\dagger W
\end{align*}
Taking operator norms and using unitary invariance, we obtain
\[
    \|VJ-JW\|^2
    \le \|W^\dagger E\|+\|E^\dagger W\|
    = 2\|E\|
    < 2\epsilon
\]
Taking square roots proves the claim.
\end{proof}

\begin{lemma}[Error Bound for Adjoint + Controlled Calls]
  Let $J: \H_1 \rightarrow \H_2$ be an isometry and let $W: \H_1 \rightarrow \H_1$,$V : \H_2 \rightarrow \H_2$ be unitaries. Define $V^c: \C \otimes \H_2 \rightarrow \C \otimes \H_2$ by $V^c = \ket{0}\bra{0} \otimes I + \ket{1}\bra{1} \otimes V$ and $W^c$ similarly. If $||VJ - JW|| < \epsilon$ then
  \begin{equation}
    ||V^\dagger J - J W^\dagger|| < \epsilon, \quad ||V^c J^c - J^c W^c|| < \epsilon
  \end{equation}
  where $J^c$ denotes $J$ composed with the canonical inclusion $\H_2 \hookrightarrow{} \C \otimes \H_2$
  \label{lem:adjoint_control}
\end{lemma}
\begin{proof}
For the adjoint call, observe that
\[
    V^\dagger J-JW^\dagger
    =-V^\dagger(VJ-JW)W^\dagger
\]
Hence unitary invariance of the operator norm gives
\[
    \|V^\dagger J-JW^\dagger\|=\|VJ-JW\|<\epsilon
\]
For the controlled call, since $J^c = I \otimes J$, expanding the expression we get that the $\ket{0}\bra{0}$ terms cancel, leaving
\[
    V^cJ^c-J^cW^c
    =\ket{1}\bra{1}\otimes(VJ-JW)
\]
This operator is block diagonal with blocks $0$ and $VJ-JW$, so
\[
    \|V^cJ^c-J^cW^c\|=\|VJ-JW\|<\epsilon
\]
\end{proof}

\section{Simulation Proof}
\label{app:sim_proof}

We will go over the proof of the simulation theorem making small modifications to \cite[Corollary 4]{low2019hamiltoniansimulationinteractionpicture} to fit our conventions.

\begin{theorem}
  Let $F: [0,1] \rightarrow L(2^q)$ be continuous, differentiable and Hermitian valued. Fix $\epsilon > 0$, integer $r$, let $\tau = 1/r$, and suppose
  \begin{equation}
    \sup_{t \in [0,1]} ||F(t)|| \leq \lambda > 0, \quad \sup_{t \in [0,1]} ||\dot{F}(t)|| \leq D, \quad \tau \leq 1/2\lambda
  \end{equation}
  There exists some $M \in \mathcal{O}(\frac{1}{\lambda \epsilon}(D + \lambda^2))$ and $\eta \in \Omega(\frac{\epsilon^4}{r^2})$ such that if $F_j$ are $(\lambda,M,a_0)$-matrix encodings of $F|_{[(j - 1)\tau,\tau]}$ and $\overline{F}_j$ are unitaries in $L(M2^{q + a_0})$ with the property
  \begin{equation}
    ||\overline{F}_j - F_j|| < \eta
  \end{equation}
  then there exists a unitary $\overline{\E(F)}$ on $\mathcal{Q}^{q + a_1}$ such that
  \begin{equation}
    ||\overline{\E(F)}J_{a_1} - J_{a_1}\E(F)|| < \epsilon
  \end{equation}
  The circuit has the following costs:
  \begin{enumerate}
    \item $\poly(\log (1/\epsilon), r)$ total calls to $\overline{F}_j$.
    \item $\poly(q,a_0,\lambda, D, \log{(1/\epsilon)}, r)$ gates and qubits.
  \end{enumerate}
\end{theorem}

\begin{proof}
  Following the proof of \cite[Corollary 4]{low2019hamiltoniansimulationinteractionpicture} we will split the time evolution operator $\E(F)$ into $\E(F) = \prod_{j = 1}^r \E(F_j)$. With ideal $(\lambda,M,a_0)$-matrix encodings of $F_j$ the proof gives a circuit $V_j$ with $W_j = (I \otimes \bra{0}_a)V_j(I \otimes \ket{0}_a)$ such that
  \begin{equation}
  ||W_j - \E(F_j)|| < \delta
  \label{eq:2}
\end{equation}
where $V_j$ makes $C_\delta = \mathcal{O}(\log(1/\delta))$ calls to $F_j$ and uses $\poly (\log (1/\delta),\lambda,D,a_0,q)$ gates and qubits. We would like to analyze the error which accrues by replacing calls to $F_j$ with $\eta$-approximations $\overline{F}_j$. We call this circuit $\overline{V}_j$ and pick the value of $\eta$ later. For some unitaries $U_i$ we can write
\begin{equation}
  V_j = U_1F_j\dots U_{C_\delta} F_{j} U_{C_\delta + 1}, \quad \overline{V}_j = U_1\overline{F}_j\dots U_{C_\delta}\overline{F}_j U_{C_\delta + 1}
  \label{eq:1}
\end{equation}
Note that $V_j$ may include controlled or adjoint calls to $F_j$ but we have suppressed this choice since using Lemma \ref{lem:adjoint_control} $||\overline{F}_{j}^\dagger - F_{j}^\dagger|| < \eta$ and similarly for controlled calls. By Lemma \ref{lem:product_clean}, using the fact that all terms in equation \eqref{eq:1} are unitary,
\begin{equation}
  ||V_j - \overline{V}_j|| < C_\delta \eta \implies ||W_j - (I \otimes \bra{0}_a)\overline{V}_j(I \otimes \ket{0}_a)|| < C_\delta \eta
\end{equation}
Note that the implication follows since we can use the same lemma with the fact that $I \otimes \ket{0}_a$ and its adjoint have operator norm $\leq 1$. Using the triangle inequality we can combine this with equation \eqref{eq:2} to get
\begin{equation}
  ||(I \otimes \bra{0}_a)\overline{V}_j(I \otimes \ket{0}_a) - \E(F_j)|| < C_\delta \eta + \delta
\end{equation}
Using Lemma \ref{lem:product_clean} again,
\begin{equation}
  \left|\left|(I \otimes \bra{0}_a) \left(\prod_{j = 1}^r \overline{V}_j\right)(I \otimes \ket{0}_a) - \E(F)\right|\right| = \left|\left|\prod_{j = 1}^r (I \otimes \bra{0}_a)\overline{V}_j(I \otimes \ket{0}_a) - \E(F)\right|\right| < rC_\delta \eta + r\delta
\end{equation}
Finally, we can use Lemma \ref{lem:compress_to_clean} to get that  
\begin{equation}
  \left|\left| \left(\prod_{j = 1}^L \overline{V_j}\right)J_{a_1} - J_{a_1}\E(F)\right|\right| < \sqrt{2rC_\delta \eta + 2r\delta}
\end{equation}
Since $C_\delta = \mathcal{O}(\log(1/\delta))$ there exists constants $C,\delta_0$ such that for $\delta \leq \delta_0$, $C_\delta \leq C \log(1/\delta)$. Now pick a choice of $0 < \epsilon < 1$. If we set $\delta = \min\{\delta_0, \frac{\epsilon^2}{4r}\}$ and $\eta = \frac{\epsilon^4}{16Cr^2} \leq \frac{\epsilon^2}{4r C \log(1/\delta)}$ then the right-hand side of the above equation is bounded above by $\epsilon$ and $\eta \in \Omega(\frac{\epsilon^4}{r^2})$. Further, plugging in the choice of $\delta$ into the earlier cost bounds and using the fact that we make $r$ calls to $\overline{V}_j$, we get the correct costs in terms of $\epsilon$. 
\end{proof}

\section{Polynomial Properties}

\label{app:polynomials}

\begin{proof}[Proof of Lemma \ref{lem:reflection_sym}]
  The symmetry in the weight function $\omega_K$ comes from
  \begin{equation}
    \omega_K(N - x) = \binom{N}{N - x}(1/2)^{N - x}(1 - 1/2)^{N - (N - x)} = \binom{N}{x}(1/2)^x(1 - 1/2)^{N - x} = \omega_K(x)
  \end{equation}
  For the next part, we use the generating function of the Kravchuck polynomials.
  \begin{equation}
    G_x(t) = (1 + t)^{N - x}(1 - \frac{1 - p}{p}t)^x = (1 + t)^{N - x}(1 - t)^x
  \end{equation}
  Similarly,
  \begin{equation}
    G_{N - x}(t) = (1 + t)^{N - (N - x)}(1 - t)^{N - x} = (1 + t)^x(1 - t)^{N - x} = G_x(-t)
  \end{equation}
  If we plug in the definition of the generating function we get the desired result. 
\end{proof}

\section{Parameter Generator and Bound Calculations}
\label{app:explicit_bound}

\begin{proof}[Proof of Theorem \ref{thm:explicit_formula}]
  Let $p_n(x) = Q_n(x)/\sqrt{h(n)}$. With this,
  For $n > m$ and $\theta \in \{\alpha,\beta\}$, 
  \begin{equation}
    (G_\theta(x))_{nm} = \inner{\partial_\theta (\sqrt{\omega} p_n)}{\sqrt{\omega}p_m}_{\ell_2} = \inner{\partial_\theta p_n}{p_m}_\omega + \frac{1}{2}\sum_{x = 0}^N (\partial_\theta \omega)_xp_n(x)p_m(x)
    \label{eq:generator_expression}
  \end{equation}
  We will use \cite[Corollary 2.16]{urn:nbn:de:hebis:34-2014071645714} to write $\partial_\theta Q_n = c_{nn}^\theta Q_n + \sum_{m < n}c_{nm}^\theta Q_m$ for some constant $c_{nn}^{\theta}$ and for the $n > m$ constants,
\begin{equation}
  c_{nm}^\alpha = \frac{2m + s + 1}{(n - m)(n + m + s + 1)} \prod_{j = m}^{n - 1} \frac{(j + 1)(j + \beta + 1)}{(j + \alpha + 1)(j + s + 1)}
  \label{eq:c_a}
\end{equation}
\begin{equation}
  c_{nm}^\beta = \frac{(-1)^{n - m}(2m + s + 1)}{(n - m)(n + m + s + 1)} \prod_{j = m}^{n - 1} \frac{j + 1}{j + s + 1}
  \label{eq:c_b}
\end{equation}
Using this we can compute
  \begin{align}
    \partial_\theta p_n = \frac{\partial_\theta Q_n}{\sqrt{h_n}} - \frac{1}{2}(\partial_\theta \log h_n)p_n 
                        = \left(c_{nn}^\theta - \frac{1}{2}\partial_\theta \log h_n \right) p_n + \sum_{m < n}c_{nm}^\theta \sqrt{\frac{h_m}{h_n}} p_m
  \end{align}
and by orthonormality of the Hanh polynomials we get
\begin{equation}
  \inner{\partial p_n}{p_m} = c_{nm}^\theta \sqrt{\frac{h_m}{h_n}}
\end{equation}
Next, we want to compute the sum in equation \eqref{eq:generator_expression}. To do so, differentiate the orthogonality expression 
\begin{equation}
  0 = \partial_\theta\inner{p_n}{p_m} = \inner{\partial p_n}{p_m} + \inner{p_n}{\partial p_m} + \sum_{x = 0}^N (\partial_\theta \omega)_xp_n(x)p_m(x)
\end{equation}
since $\partial p_m$ has degree at most $m$ and $m < n$, it must be orthogonal to $p_n$ which gives us that the sum is $-\inner{\partial_\theta p_n}{p_m}$. Putting this all together,
\begin{equation}
  (G_{\theta}(x))_{nm} = \frac{1}{2} c_{nm}^\theta \sqrt{\frac{h_m}{h_n}}
  \label{eq:g}
\end{equation}
We will show that the right-hand side is the correct expression. Fixing $j$ and using the definition of the Hahn normalization from equation \ref{eq:hanh_norm} we can write
\begin{equation}
  h_j = \frac{(-1)^{j}(j + s + 1)^{N + 1}(\beta + 1)^{\overline{j}}j!}{(2j + s + 1)(\alpha + 1)^{\overline{j}}(-N)^{\overline{j}}N!} = \frac{(j + s + 1)^{\overline{N + 1}}(\beta + 1)^{\overline{j}}(N - j)!}{(2j + s + 1)(\alpha + 1)^{\overline{j}}(N!)^2}
\end{equation}
using this
\begin{equation}
  \frac{h_j}{h_{j + 1}} = \frac{(j + s + 1)(N - j)(2j + s + 3)(j + \alpha + 1)}{(N + j + s + 2)(j + \beta + 1)(j + 1)(2j + s + 1)} 
\end{equation}
Starting with the $\alpha$ case, take the $j$th term from the definition of $c_{nm}^{\alpha}$ (equation \eqref{eq:c_a}). Then
\begin{align}
  \left(\frac{(j + 1)(j + \beta + 1)}{(j + \alpha + 1)(j + s + 1)}\right)^2 \frac{h_j}{h_{j + 1}} = \frac{(j + 1)(j + \beta + 1)(N - j)(2j + s + 3)}{(j + \alpha + 1)(j + s + 1)(N + j + s + 2)(2j + s + 1)} = \left(\frac{r_{j + 1}^\alpha}{r_{j}^\alpha}\right)^2
\end{align}
Taking the product over $j = m, \dots, n - 1$, taking the square root, and multiplying both sides by $\frac{(2m + s + 1)}{(n - m)(n + m + s + 1)}$ gives $c_{nm}^\alpha \sqrt{\frac{h_m}{h_n}} = \frac{r_{n}^\alpha}{r_{m}^\alpha} \frac{(2m + s + 1)}{(n - m)(n + m + s + 1)}$. Combining this with equation \eqref{eq:g} gives the desired result. For the $\beta$ case, take the $j$th term of $c_{nm}^\beta$ (equation \eqref{eq:c_b})
\begin{equation}
  \left(\frac{(j + 1)}{(j + s + 1)}\right)^2 \frac{h_j}{h_{j + 1}} = \frac{(j + 1)(j + \alpha + 1)(N - j)(2j + s + 3)}{(j + \beta+ 1)(j + s + 1)(N + j + s + 2)(2j + s + 1)} = \left(\frac{r_{j + 1}^\beta}{r_{j}^\beta}\right)^2
\end{equation}
the same algebra gives the desired result.
\end{proof}

\begin{proof}[Proof of Lemma \ref{lem:closed_form}]
For $n > m$
\begin{equation}
  \left(\frac{r_{n}^\alpha}{r_{m}^\alpha}\right)^2 = \prod_{j = m}^{n - 1} \left(\frac{r_{j + 1}^{\alpha}}{r_{j}^\alpha}\right) = \prod_{j = m}^{n - 1} \frac{(2j + s + 3)(j + \beta + 1)(j + 1)(N - j)}{(2j + s + 1)(j + \alpha + 1)(j + s + 1)(N + j + s + 2)}
  \label{eq:rising_product}
\end{equation}
Note that 
\begin{equation}
  \prod_{j = m}^{n - 1} \frac{2j + s + 3}{2j + s + 1} = \prod_{j = m}^{n - 1} \frac{2(j + 1) + s + 1}{2j + s + 1} = \frac{2n + s + 1}{2m + s + 1}
\end{equation}
Using the fact that
\begin{equation}
  \prod_{j = m}^{n - 1} (j + a) = \frac{\Gamma(n + a)}{\Gamma(m + a)}
\end{equation}
we get the other terms. 
\end{proof}

\begin{lemma}
  Let $\mathcal{T} \subseteq (0,\infty)^2$ be compact. Then there exist constants $c,C > 0$ such that for all $j \geq 0$ and for all $u,v \in \mathcal{T}$
  \begin{equation}
    c(j + 1)^{u - v} \leq \frac{\Gamma(j + u)}{\Gamma(j + v)} \leq C(j + 1)^{u - v}
  \end{equation}
  \label{lem:frac_bound}
\end{lemma}
\begin{proof}
Choose $0<a<b$ such that $\mathcal T\subseteq[a,b]^2$. The digamma function is defined $\psi = (\log \Gamma)'$. By the digamma asymptotic \cite[Eq.~(5.11.2)]{NIST:DLMF}, $\psi(x)=\log x+O(1/x)$ as $x\to\infty$. Thus, uniformly for
$t\in[a,b]$,
\[
    \psi(j+t)-\log(j+1)
    = \log\left(1+\frac{t-1}{j+1}\right)+O(1/j)
    = O(1/j)
\]
as $j\to\infty$. On every bounded range of $j\geq 0$, the left-hand
side is continuous in $(j,t)$ since $j+t\geq a>0$. Hence there
exists $M>0$ such that
\[
    |\psi(j+t)-\log(j+1)|\leq M
\]
for all $j\geq 0$ and $t\in[a,b]$. Using this, for every $(u,v)\in\mathcal T$ we have
\[
    \left|\log\frac{\Gamma(j+u)}{\Gamma(j+v)}
          -(u-v)\log(j+1)\right|
    =\left|\int_v^u \bigl(\psi(j+t)-\log(j+1)\bigr)\,dt\right|
    \leq M|u-v|
    \leq M(b-a)
\]
Exponentiating gives the claimed bounds with $c=e^{-M(b-a)}$ and $C=e^{M(b-a)}$.
\end{proof}

\begin{proof}[Proof of Theorem \ref{thm:bound}]
  We will start with proving the $\alpha$ case of equation \eqref{eq:quantity}, and $\beta$ follows from symmetry. Pick $x = (\alpha,\beta) \in \mathcal{R}$, set $s = \alpha + \beta$ and $n = m + k$. First we bound,
  \begin{equation}
    2|\omega_{m,k}^\alpha(x)| = 4k(G_\alpha(x))_{m + k,m} = 2\frac{r_{n}^\alpha}{r_{m}^\alpha} \frac{(2m + s + 1)}{(n + m + s + 1)}
    \label{eq:omega}
  \end{equation}
  We will bound all the terms in the decomposition of Lemma \ref{lem:exact}. First observe, 
  \begin{equation}
    \frac{\Gamma(N - m + 1)\Gamma(N + m + s + 2)}{\Gamma(N - n + 1)\Gamma(N + n + s + 2)} = \prod_{j = m}^{n - 1} \frac{(N - j)}{(N + j + s + 2)} \leq 1
  \end{equation}
  Define $R = \frac{n + 1}{m + 1} \geq 1$. Then, 
  \begin{equation}
    \frac{2n + s + 1}{2m + s + 1} \leq R
  \end{equation}
  Then using Lemma \ref{lem:frac_bound} with compact set $\{1, s + 1, \beta + 1, \alpha + 1\}$ and $u = \beta + 1$, $v = \alpha + 1$ we get
  \begin{equation}
    \frac{\Gamma(n + \beta + 1)\Gamma(m + \alpha + 1)}{\Gamma(m + \beta + 1)\Gamma(n + \alpha + 1)} \leq \frac{C(n + 1)^{\beta - \alpha}}{c(m + 1)^{\beta- \alpha}} = C/c R^{\beta - \alpha}
  \end{equation}
The remaining two Gamma terms get bounded in the same way by $C/c R^{-s}$. Multiplying all the bounds we have 
\begin{equation}
  \left(\frac{r_{n}^\alpha}{r_{m}^\alpha}\right)^2 \leq (C/c)^4 R^{1 - 2\alpha}, \quad \left(\frac{r_{n}^\alpha}{r_{m}^\alpha}\right) \leq (C/c)^2 R^{1/2 - \alpha}
\end{equation}
Using the compactness of $\mathcal{R}$ and the fact that $s > -1$ there exist constants $a,b > 0$ such that $a < s + 1 < b$ and with these
\begin{equation}
  \frac{2m + s + 1}{n + m + s + 1} \leq \frac{2m + b}{n + a} \leq \frac{\max\{2,b\}(m + 1)}{\min\{1,a\}(n + 1)} = \frac{\max\{2,b\}}{\min\{1,a\}}R^{-1}
\end{equation}
Setting $C_\mathcal{R} = 2(C/c)^2 \frac{\max\{2,b\}}{\min\{1,a\}}$ gives $C_\mathcal{R}R^{-1/2-\alpha}$ as an upper bound for equation \eqref{eq:omega} and since $\alpha > -1/2$ we have that the $C_\mathcal{R}R^{-1/2 - \alpha} \leq C_\mathcal{R}$.

Next we address the derivative bounds. Applying $\ln$ and taking $\partial_\alpha$ of both sides of equation \eqref{eq:rising_product} gives 
\begin{equation}
  2\partial_\alpha \ln \left(\frac{r_{n}^\alpha}{r_{m}^\alpha}\right) = \sum_{j = m}^{n - 1} \frac{1}{2j + s + 3} - \frac{1}{2j + s + 1} - \frac{1}{j + \alpha + 1} - \frac{1}{j + s + 1} - \frac{1}{N + j + s + 2}
\end{equation}
Each of the $5$ terms has magnitude $\leq \frac{1}{j}$ and since the $n$th Harmonic number ($\sum_{j = 1}^n 1/j$) is $\mathcal{O}(\log(n))$ \cite{villarino2005sharpboundsharmonicnumbers} we have
\begin{equation}
  \left|\partial_\alpha \ln \left(\frac{r_{n}^\alpha}{r_{m}^\alpha}\right)\right| \in \mathcal{O}(q)
\end{equation}
We will use the identity $|\omega_{m,k}^\alpha| |\partial_\alpha \ln |\omega_{m,k}^\alpha|| = |\partial_\alpha \omega_{m,k}^\alpha|$. Observe,
\begin{equation}
  |\partial_\alpha \ln |\omega_{m,k}^\alpha|| \leq \left|\partial_\alpha \ln \left(\frac{r_{n}^\alpha}{r_{m}^\alpha}\right)\right|  + \left|\frac{1}{2m + s + 1} - \frac{1}{n + m + s + 1}\right|
\end{equation}
From the calculation above, the right-hand side is clearly $\mathcal{O}(q)$ and since we already have the bound $|\omega_{m,k}^\alpha| \leq C_\mathcal{R}$ we get the desired result. A similar calculation for the other derivatives completes their proof. 

Finally, to get the statements which bound the operator norm of $K_\theta$, note that $||W_k|| = \max_{m} \omega_{m,k}^\theta \leq C_\mathcal{R}$ and then using the decomposition 
\begin{equation}
  K_\theta = \frac{i}{2}\sum_{k = 1}^N \frac{W - W^\dagger}{k}
\end{equation}
with the triangle inequality and the fact that $\sum_{k = 1}^N 1/k \in \mathcal{O}(\log N)$ gives $||K_\theta|| \leq C_\mathcal{R}\mathcal{O}(q)$. The same argument applies for $\dot{K}_\theta$.
\end{proof}

\end{document}